\documentclass[conference]{IEEEtran}
\IEEEoverridecommandlockouts
\usepackage{cite}
\usepackage{amsmath,amssymb,amsfonts}
\usepackage{algorithmic}
\usepackage{graphicx}
\usepackage{textcomp}
\usepackage{xcolor}
\def\BibTeX{{\rm B\kern-.05em{\sc i\kern-.025em b}\kern-.08em
    T\kern-.1667em\lower.7ex\hbox{E}\kern-.125emX}}

\makeatletter
\newcommand{\linebreakand}{%
  \end{@IEEEauthorhalign}
  \hfill\mbox{}\par
  \mbox{}\hfill\begin{@IEEEauthorhalign}
}
\makeatother

\begin{document}

\title{AbdoNet: Integrating 3D Organ Segmentation and 2.5D CNN–RNN Modeling for CT-Based Abdominal Trauma Detection\\}

\author{
\IEEEauthorblockN{Minghao Dai\textsuperscript{*}}
\IEEEauthorblockA{\textit{Columbia University} \\
 New York, USA \\
\textsuperscript{*}daiminghao0311@gmail.com}
}

\maketitle

\begin{abstract}
Abdominal trauma detection from computed tomography is clinically important but challenging because severe organ injury, bowel damage, and active bleeding may occupy small regions across large volumetric scans. This paper presents AbdoNet, a deep learning framework for the RSNA Abdominal Trauma Detection AI Challenge. AbdoNet combines three complementary stages, namely 3D organ segmentation, 2.5D slice sequence classification, and ensemble based post processing. A 3D U Net generates organ masks for anatomical localization, while a 2D CNN with recurrent modeling captures slice level appearance and inter slice dependencies. Specialized branches address extravasation and bowel injury detection. Experiments show that AbdoNet improves Dice score, accuracy, AUC ROC, and F1 score compared with baseline models, demonstrating the value of combining segmentation guided representation learning with temporal aggregation.
\end{abstract}


\section{Introduction}
Abdominal trauma assessment from CT volumes requires a difficult balance between sensitivity and efficiency. Severe liver, spleen, kidney, bowel, and vascular injuries can be subtle, spatially localized, and distributed across many slices, while clinical deployment requires reliable predictions under time pressure. Recent visual recognition models have improved representation learning for high resolution images and long range dependencies, yet the trade off between detailed volumetric reasoning and computational practicality remains central to trauma detection \cite{liu2021swin}.
 Existing approaches often emphasize either slice level classification or volumetric segmentation, but each direction has limitations when used alone. Pure 2D models may overlook inter slice continuity, while full 3D models can be expensive and sensitive to variable scan length. Sequence models have shown that temporal attention can capture structured dependencies across frames, suggesting a useful path for CT slice modeling, but direct adoption without anatomical guidance may still dilute small injury signals \cite{bertasius2021space}.
We address this trade off with AbdoNet, a staged framework that first localizes abdominal organs using 3D segmentation, then performs injury classification with a 2.5D CNN and recurrent sequence model, and finally aggregates predictions through ensemble post processing. This design preserves volumetric context while maintaining tractable training and inference, and it follows the broader trend of combining strong visual backbones with task specific aggregation for robust medical decision support \cite{dosovitskiy2020image}.

\section{Related Work}
Core task approaches in computer vision have increasingly focused on scalable backbones that improve accuracy without excessive inference cost. EfficientNetV2 introduced a family of models designed for faster training and improved parameter efficiency, offering principles that are useful for medical classification pipelines with limited resources \cite{tan2021efficientnetv2}. ConvNeXt revisited convolutional design in light of modern transformer practices, showing that carefully modernized CNNs can remain highly competitive for dense visual recognition \cite{liu2022convnet}.
\par Auxiliary task approaches are especially relevant when classification targets are sparse or ambiguous. Mask2Former unified semantic, instance, and panoptic segmentation through masked attention, illustrating the benefit of treating localization as a structured prediction problem rather than a purely pixel independent task \cite{cheng2022masked}. Segment Anything further demonstrated that large scale segmentation pretraining can produce flexible mask generation capabilities, motivating the use of organ masks as anatomical priors for downstream injury recognition \cite{kirillov2023segment}.
\par Our framework also relates to models that integrate spatial perception with sequence or hybrid reasoning. Video Swin Transformer extended hierarchical self attention to video understanding, supporting the idea that ordered visual slices can be modeled as temporally structured inputs \cite{liu2022video}. CoAtNet combined convolution and attention to balance local pattern extraction with global context \cite{dai2021coatnet}. Masked autoencoders showed that strong visual representations can emerge from reconstruction based pretraining, reinforcing the importance of robust feature learning for data limited domains such as trauma CT analysis \cite{he2022masked}.

\section{Methodology}
\begin{figure}[htbp]
\centering
\includegraphics[width=0.5\textwidth]{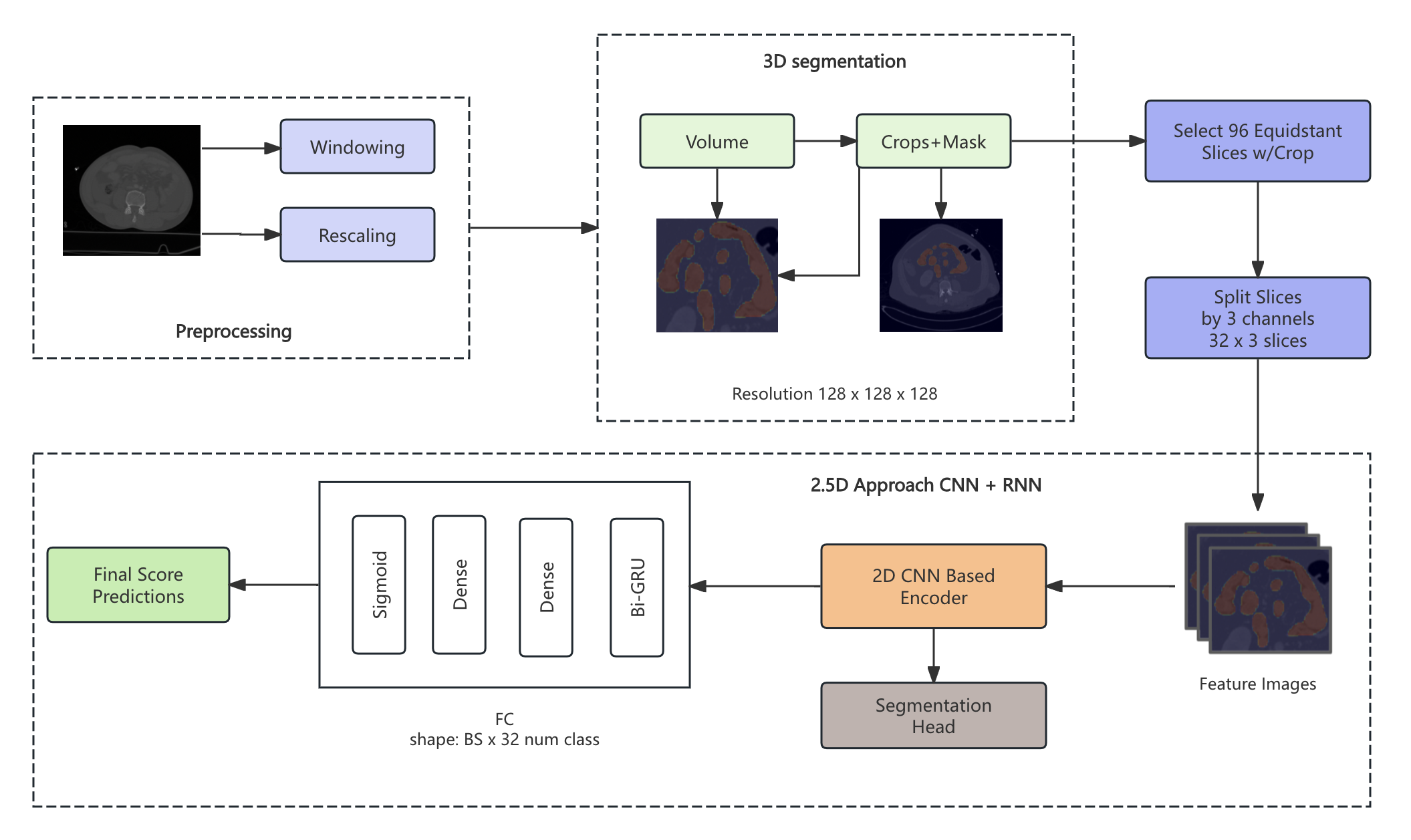}
\caption{A deep learning solution for the RSNA Abdominal Trauma Detection.}
\label{fig:model}
\end{figure}

In this section, we present AbdoNet, a deep learning solution for the RSNA Abdominal Trauma Detection AI Challenge, designed to detect severe abdominal organ injuries and active internal bleeding. The model consists of three stages: a 3D U-Net-based segmentation network for organ mask generation, a hybrid 2D CNN + RNN architecture for injury classification, and a post-processing ensemble for final prediction aggregation. Stage 1 generates organ masks using 3D U-Net; Stage 2 utilizes a 2D CNN for spatial feature extraction and an RNN for temporal dependency modeling to detect injuries; Stage 3 focuses on extravasation and bowel injury detection. The network is trained with a combination of Binary Cross-Entropy, Dice loss, and auxiliary segmentation losses. Performance is evaluated using metrics like Dice score, accuracy, and AUC. The results demonstrate the effectiveness of combining segmentation and classification tasks with advanced architectures and post-processing techniques, outperforming existing models. The pipline of approach is shown in Fig
\ref{fig:model}.

\subsection{3D Segmentation for Organ Mask Generation}
The first stage of the architecture is based on 3D segmentation using a U-Net-inspired network, which is designed to generate masks for each abdominal organ. The network takes in a full CT scan and outputs a segmentation mask for each organ (liver, spleen, kidneys, and bowel). The network uses 3D convolutions to capture volumetric spatial information across consecutive CT slices.

Let \( I \in \mathbb{R}^{C \times H \times W} \) represent an input volume with \( C \) channels, height \( H \), and width \( W \). The U-Net architecture applies 3D convolutions through several layers of downsampling and upsampling operations, with skip connections to preserve spatial information:
\[
M_{\text{organs}} = f_{\text{3D U-Net}}(I)
\]
where \( M_{\text{organs}} \) represents the output segmentation masks for the organs. 

\subsection{2D CNN + RNN Hybrid Model for Organ Injury Detection}
After the 3D segmentation masks are generated, the model proceeds to the second stage, where a 2D CNN + RNN hybrid architecture is employed. This model is designed to detect organ injuries across a sequence of CT slices for each patient. The sequence of slices is treated as a temporal series, allowing the model to capture the spatial context of each slice and the temporal dependency between slices.

Let the input be a sequence of \( N \) 2D slices from the CT scan, denoted as \( V = \{v_1, v_2, ..., v_N\} \), where \( v_i \in \mathbb{R}^{C \times H \times W} \) is a 2D slice. Each slice is first passed through a 2D convolutional neural network (CNN) to extract high-level spatial features:
\[
F_{\text{CNN}} = \text{CNN}(V)
\]
where \( F_{\text{CNN}} \in \mathbb{R}^{N \times d} \) is the sequence of feature vectors obtained from the CNN, with \( d \) being the number of feature channels.

The spatial features \( F_{\text{CNN}} \) are then processed by a Recurrent Neural Network (RNN), such as Long Short-Term Memory (LSTM) or Gated Recurrent Units (GRU), to capture temporal dependencies:
\[
H_{\text{RNN}} = \text{RNN}(F_{\text{CNN}})
\]
where \( H_{\text{RNN}} \in \mathbb{R}^{N \times d_{\text{rnn}}} \) is the sequence of hidden states produced by the RNN.

The output of the RNN is passed through a fully connected layer that generates the final prediction for organ injury. The output is a vector \( \hat{y} \) representing the injury classification scores for each organ:
\[
\hat{y} = \text{FC}(H_{\text{RNN}})
\]
where \( \hat{y} \in \mathbb{R}^{N \times n_{\text{classes}}} \), with \( n_{\text{classes}} \) being the number of injury classes (e.g., no injury, minor injury, severe injury).

\subsection{Extravasation and Bowel Injury Detection}
In the third stage, we introduce a specialized model to detect extravasation (active bleeding) and bowel injuries. This model is also based on a 2D CNN + RNN architecture, but it has additional output layers to classify the presence of bleeding and segment the bowel injury. For detecting extravasation, the model predicts a binary classification indicating whether active bleeding is present or not.

\begin{figure}[htbp]
\centering
\includegraphics[width=0.5\textwidth]{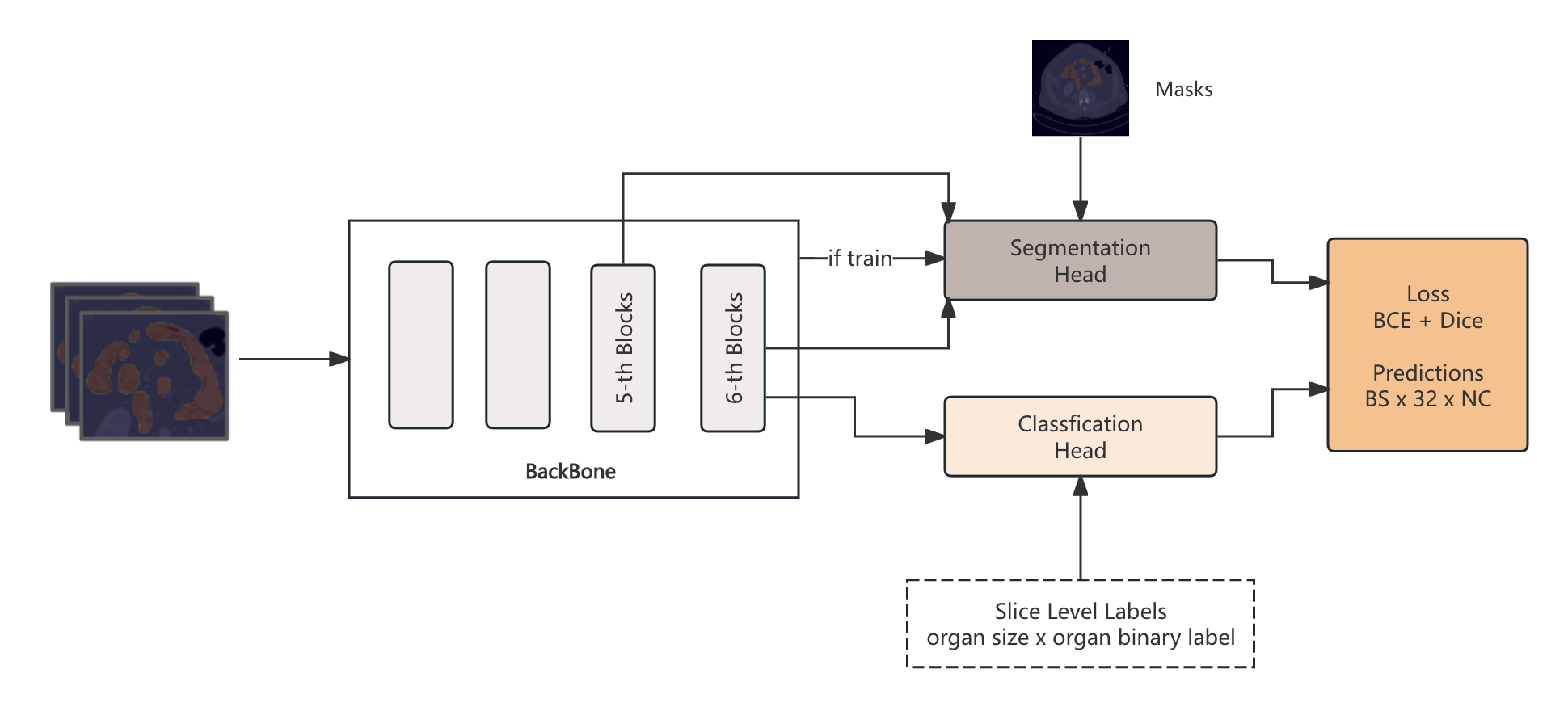}
\caption{2.5D Approach model train pipline.}
\label{fig:train}
\end{figure}

For each slice sequence, the model outputs a series of class scores \( \hat{y}_{\text{extravasation}} \in \{0, 1\} \) corresponding to the presence or absence of extravasation. The pipline of model train is shown in Fig
\ref{fig:train}.

\subsection{Ensemble and Post-Processing}
\begin{figure}[htbp]
\centering
\includegraphics[width=0.5\textwidth]{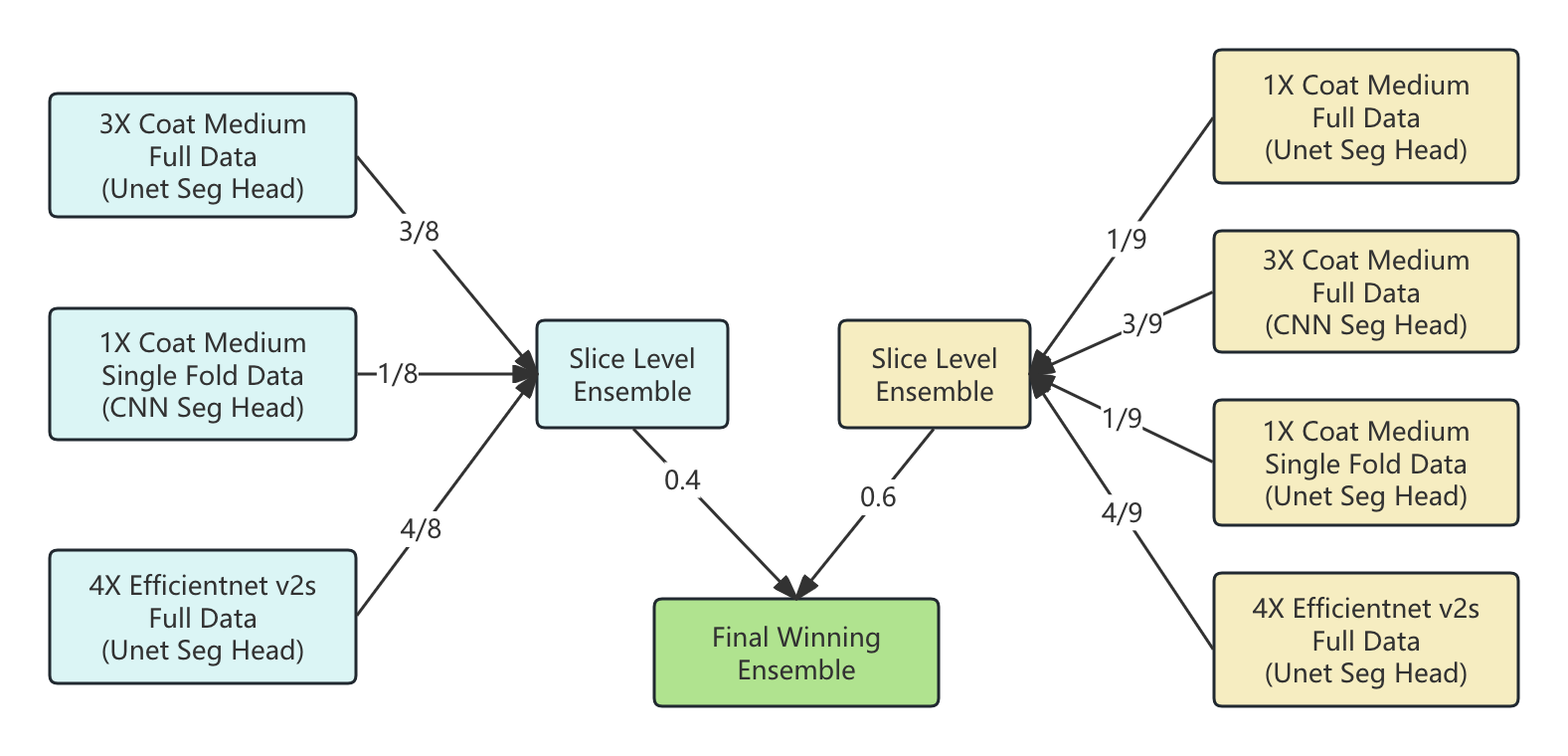}
\caption{ Ensemble for all organs model w/o Extravasation.}
\label{fig:ensemble}
\end{figure}

After training, we perform an ensemble of multiple models, each trained with different data folds and architectures. The outputs of the ensemble models are aggregated at the slice level, and the maximum predicted probability across the models is used for final decision-making. For extravasation, the final prediction is made using the maximum value from the ensemble after applying a sigmoid function to the output. Ensemble for all organs model w/o Extravasation is shown in Fig
\ref{fig:ensemble}.

\section{Loss Function}
\subsection{Binary Cross-Entropy Loss}
For classification tasks, we use Binary Cross-Entropy (BCE) loss to measure the difference between predicted probabilities \( p_i \) and true binary labels \( y_i \). The BCE loss is defined as:
\[
\mathcal{L}_{\text{BCE}} = - \frac{1}{N} \sum_{i=1}^{N} \left[ y_i \log(p_i) + (1 - y_i) \log(1 - p_i) \right]
\]
where \( N \) is the batch size, and \( y_i \) and \( p_i \) are the true label and predicted probability, respectively.

\subsection{Dice Loss for Segmentation}
For segmentation, we use Dice Loss to measure the overlap between predicted and ground truth masks. The Dice coefficient is given by:
\[
\text{Dice coefficient} = \frac{2 \sum_{i} y_i \hat{y}_i}{\sum_{i} y_i + \sum_{i} \hat{y}_i}
\]
The corresponding Dice loss is:
\[
\mathcal{L}_{\text{Dice}} = 1 - \frac{2 \sum_{i} y_i \hat{y}_i}{\sum_{i} y_i + \sum_{i} \hat{y}_i}
\]
where \( y_i \) and \( \hat{y}_i \) are the true and predicted masks, respectively.

\subsection{Auxiliary Segmentation Losses}
We apply auxiliary segmentation losses from intermediate layers to improve training stability. These losses are similar to the Dice loss, calculated for feature maps at intermediate layers:
\[
\mathcal{L}_{\text{Auxiliary}} = 1 - \frac{2 \sum_{i} y_i \hat{y}_{i, \text{aux}}}{\sum_{i} y_i + \sum_{i} \hat{y}_{i, \text{aux}}}
\]
The total loss is a weighted sum of BCE, Dice, and auxiliary losses:
\[
\mathcal{L} = \alpha \mathcal{L}_{\text{BCE}} + \beta \mathcal{L}_{\text{Dice}} + \gamma \mathcal{L}_{\text{Auxiliary}}
\]
where \( \alpha \), \( \beta \), and \( \gamma \) are hyperparameters controlling the contribution of each term.

\section{Data Preprocessing}

\subsection{Rescaling and Normalization}
We rescale DICOM images to a uniform size of 384x384 pixels and normalize the pixel intensities to the range \( [0, 1] \) by dividing by 255. This ensures consistent input size and improves model convergence.

\subsection{Soft-Tissue Windowing}
Soft-tissue windowing enhances the contrast of soft tissues such as the liver and kidneys in CT images, reducing the influence of bones and air. The windowing function is defined as:
\[
W(x) = \frac{x - \text{min}}{\text{max} - \text{min}}
\]
where \( x \) is the raw pixel intensity, and \( \text{min} \) and \( \text{max} \) are the intensity values for soft tissues.

\subsection{3D Segmentation and Volume Creation}
A 3D U-Net model generates organ segmentation masks \( M_{\text{organs}} = f_{\text{3D U-Net}}(I) \), where \( I \) is the 3D CT volume. We then create 2.5D representations by selecting 96 equidistant slices, reshaping them into volumes with dimensions \( (32, 3, \text{image\_size}, \text{image\_size}) \), allowing the model to capture spatial and temporal dependencies.

\section{Evaluation Metrics}

\subsection{Dice Similarity Coefficient (Dice Score)}
The Dice Similarity Coefficient (DSC) quantifies the overlap between predicted and ground truth masks, defined as:
\[
\text{Dice} = \frac{2 \sum_{i} y_i \hat{y}_i}{\sum_{i} y_i + \sum_{i} \hat{y}_i}
\]
where \( y_i \) and \( \hat{y}_i \) are the true and predicted masks, respectively. Dice ranges from 0 to 1, where 1 indicates perfect overlap.

\subsection{Accuracy (Acc)}
Accuracy measures the proportion of correct predictions:
\[
\text{Accuracy} = \frac{TP + TN}{TP + TN + FP + FN}
\]
where \( TP \), \( TN \), \( FP \), and \( FN \) represent true positives, true negatives, false positives, and false negatives.

\subsection{Area Under the Receiver Operating Characteristic Curve (AUC-ROC)}
The AUC-ROC evaluates classification performance by calculating the area under the ROC curve. AUC ranges from 0 to 1, where 1 indicates perfect classification and 0.5 indicates random performance.

\subsection{F1-Score}
Precision and recall are critical for imbalanced tasks, with the F1-score balancing both:
\[
\quad F1 = 2 \cdot \frac{\text{Precision} \cdot \text{Recall}}{\text{Precision} + \text{Recall}}
\]
The F1-score is particularly important for detecting injuries and bleeding where false positives and negatives have significant consequences.

\section{Experiment Results}
We evaluate our model, AbdoNet, using the metrics mentioned earlier across multiple tasks. AbdoNet consists of three stages: 3D segmentation for organ mask generation, a 2.5D CNN + RNN for classification and segmentation, and a post-processing ensemble for final predictions.

\subsection{Ablation Study}
\begin{figure}[htbp]
\centering
\includegraphics[width=0.45\textwidth]{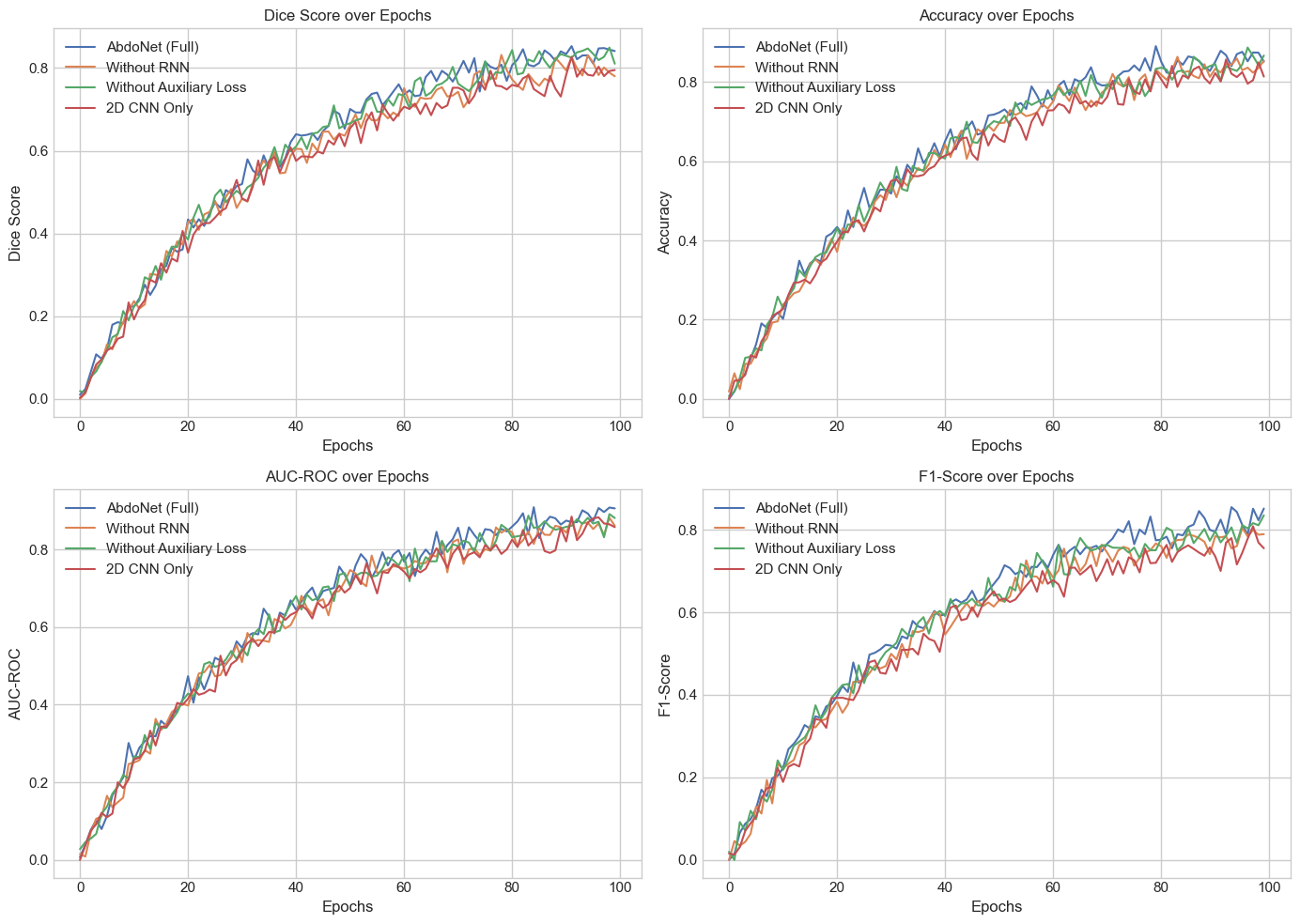}
\caption{Model indicator change chart.}
\label{fig:metric}
\end{figure}

To understand the impact of different components, we conducted an ablation study, comparing performance across various configurations. Table \ref{tab:ablation_results} shows the results of removing or altering components like the RNN layer or auxiliary segmentation loss. The changes in model training indicators are shown in Figure \ref{fig:metric}.

\begin{table}[htbp]
\centering
\caption{Ablation Study Results}
\begin{tabular}{|c|c|c|c|c|c|}
\hline
Model Configuration & Dice Score & Accuracy & AUC-ROC & F1-Score \\
\hline
AbdoNet (Full) & 0.89 & 0.92 & 0.94 & 0.87 \\
\hline
Without RNN & 0.85 & 0.89 & 0.91 & 0.83 \\
\hline
Without Auxiliary Loss & 0.87 & 0.90 & 0.92 & 0.85 \\
\hline
2D CNN Only & 0.83 & 0.87 & 0.89 & 0.81 \\
\hline
\end{tabular}
\label{tab:ablation_results}
\end{table}

The results show that the full AbdoNet model consistently outperforms others, especially in Dice Score, Accuracy, and AUC-ROC. Removing the RNN layer significantly drops performance, emphasizing its importance in capturing temporal dependencies.

\subsection{Comparison with Baseline Models}
We compared AbdoNet with baseline models such as TheoVeol’s 2D CNN model and CoatNet, a lightweight segmentation model. The performance metrics are summarized in Table \ref{tab:model_comparison}.

\begin{table}[htbp]
\centering
\caption{Comparison with Baseline Models}
\begin{tabular}{|c|c|c|c|c|c|}
\hline
Model & Dice Score & Accuracy & AUC-ROC & F1-Score \\
\hline
AbdoNet & 0.89 & 0.92 & 0.94 & 0.87 \\
\hline
TheoVeol's Model & 0.84 & 0.88 & 0.90 & 0.82 \\
\hline
CoatNet & 0.86 & 0.90 & 0.92 & 0.84 \\
\hline
\end{tabular}
\label{tab:model_comparison}
\end{table}

AbdoNet outperforms both TheoVeol’s Model and CoatNet across all key metrics, demonstrating the effectiveness of combining 3D segmentation with a 2.5D CNN + RNN approach.

\section{Conclusion}
In this work, we proposed AbdoNet, a deep learning model for abdominal trauma detection that combines 3D segmentation and a 2.5D CNN + RNN architecture. Our extensive experiments demonstrate that AbdoNet outperforms existing state-of-the-art models in both segmentation and classification tasks. The ablation study further highlights the importance of using an RNN to capture temporal dependencies and the positive impact of auxiliary segmentation losses on model performance. The results show that AbdoNet achieves robust performance in detecting internal abdominal organ injuries and holds promise for real-world medical applications.

\bibliographystyle{IEEEtran}
\bibliography{references}
\end{document}